\documentclass{aa}

\usepackage{graphicx}
\usepackage{amsmath}
\usepackage{txfonts}
\usepackage{hyperref}
\hypersetup{
   colorlinks=true,   %
   linkcolor=blue,    %
   citecolor=blue,    %
   urlcolor=blue,     %
   filecolor=blue
}

\newcommand{\ha}{\text{H}\alpha}
\newcommand{\hb}{\text{H}\beta}

\begin{document}

   \title{CLEAR Survey: Spatially Resolved Balmer Decrements at redshifts $0.6<z<1.6$}

   \titlerunning{Spatially Resolved Balmer Decrements at $0.6<z<1.6$}
   \authorrunning{Y. Cheng et al.}

   \author{Yang Cheng\inst{1,2}\corrauth{yacheng@mpia.de}
        \and Ivelina G. Momcheva\inst{1}
        \and Jasleen Matharu\inst{1}
        \and Raymond C.\ Simons\inst{3}
        \and Yingjie Cheng\inst{4}
        \and Casey Papovich\inst{5,6}
        }

   \institute{Max Planck Institute for Astronomy, K\"onigstuhl 17, 69117 Heidelberg, Germany
         \and Department of Physics and Astronomy, Heidelberg University, Im Neuenheimer Feld 226, 69120 Heidelberg, Germany
         \and Department of Engineering and Physics, Providence College, 1 Cunningham Sq, Providence, RI 02918 USA
         \and Department of Astronomy, University of Washington, Seattle, WA 98195, USA
         \and Department of Physics and Astronomy, Texas A\&M University, College Station, TX 77843-4242, USA
         \and George P. and Cynthia Woods Mitchell Institute for Fundamental Physics and Astronomy, Texas A\&M University, College Station, TX 77843-4242, USA
         }

   \date{Received July 2026}

\abstract{
We present a study of the spatial distribution of dust attenuation by tracing the resolved Balmer decrement H$\alpha$/H$\beta$ in individual star-forming galaxies using deep HST WFC3/IR slitless spectroscopy from the CLEAR Survey. Our sample includes 250 galaxies spanning the redshift range $0.6 < z < 1.6$ with stellar masses $\log(M/M_\odot) = 8.2\,- 11.4$. We derive radial mean dust attenuation profiles and investigate their dependence on stellar mass and radius. We find that dust attenuation is centrally concentrated at all stellar masses. The magnitude of dust attenuation increases with increasing stellar mass $M_\star$. The mean central dust attenuation rises from $0.70 \pm 0.77$~mag in the lowest-mass galaxies to $1.57 \pm 1.29$~mag in the highest-mass systems. The scatter in dust attenuation also depends on mass and radius. The scatter is largest in the highest-mass bin, particularly in galaxy centers, suggesting more heterogeneous dust geometries in massive systems%
. Using the dust-corrected H$\alpha$ profiles, we derive resolved star formation rate surface density profiles and parameterize them with exponential fits. The dust-corrected profiles remain centrally peaked across the full stellar mass range, with increasing central normalization toward higher masses but no clear dependence of profile slope on stellar mass. These results indicate that, despite substantial central dust obscuration, star formation remains active in galaxy centers over the probed mass and redshift range.
  }


   \maketitle
   \nolinenumbers

\section{Introduction}
Galaxy evolution is governed by various interconnected physical processes, including gas accretion, outflows, star formation, stellar and active galactic nucleus (AGN) feedback, mergers and interactions, chemical enrichment, and dust dynamics. The spatial distribution of star formation within a galaxy is a critical factor in determining its morphological and structural evolution. Understanding where and how stars form requires spatially resolved observations of star formation rate (SFR) tracers. The Balmer line series is recognized as a direct and efficient tracer of star formation, as it originates from recombination in HII regions surrounding young, massive stars. Narrow-band imaging, ground-based slit or integral field spectroscopy, and space-based spectroscopy have enabled measurements of $\ha$ emission across cosmic time \citep{ForsterSchreiber2009,Tacchella2015, Wisnioski2015, Nelson2016, ForsterSchreiber2018, Matharu2021, Matharu2022, matharu2026, Noriot2022}.

However, studies of star formation based on H$\alpha$ emission are limited by dust attenuation, as absorption and scattering by dust grains systematically reduce the observed H$\alpha$ flux.
This effect can be directly probed using the flux ratio of two Balmer emission lines, known as the Balmer decrement \citep{Calzetti1994}. Because dust attenuation in the rest-frame optical regime is stronger at shorter wavelengths, the observed Balmer decrement deviates from its intrinsic value, which is primarily determined by atomic physics \citep{osterbrock1}. This discrepancy, especially when measured from the line ratio of the first two brightest Balmer lines, $\ha$ and $\hb$, has been used to provide a quantitative measure of the dust attenuation in HII regions.

Notably, integrated spectroscopy studies of the Balmer decrement $\ha/\hb$ \citep{groves2012, Momcheva2013, maheson2023, sandles2024} have reported a positive correlation with the stellar mass $M_\star$ from the local universe to z=7. Secondary correlations with metallicity, velocity dispersion, star formation rate (SFR), and inclination angle are also reported \citep{maheson2023,Calzetti2013, reddy2015}. In a spatially resolved context, we also expect dust attenuation to vary within a galaxy, as stellar mass, star formation, and gas column density are higher towards the centers of galaxies \citep{Nelson2016,Gilli}. This would further suggest that accounting for the spatial variation of dust attenuation in galaxies is critical for accurately tracing the $\ha$-based star formation as well as for understanding galactic structural evolution.

Spatially resolved Balmer decrements have been measured in the local Universe with integral field spectroscopy \citep{Greener2020, Li2021, Lee2025}. Over the past decade, space-based slitless spectroscopy has enabled spatially resolved measurements of the Balmer decrement \citep{Nelson2015, Matharu2023, Forrey2025, Ren2026, Watson2026}. Spatially resolved dust attenuation has also been measured with the \textit{James Webb Space Telescope} (JWST)/NIRSpec \citep{Barisic2025, Tsujita2026}, and JWST/NIRCam slitless spectroscopy has enabled resolved maps of Pa$\alpha$ emission \citep{liu2024}. Using data from the 3D-HST survey, \citet{Nelson2015} found evidence for centrally concentrated dust attenuation in galaxies with stellar masses $9 < \log(M_\star/M_\odot) < 11.0$ at $z \sim 1.4$. More recently, \citet{Matharu2023} extended this analysis to $z < 2.4$ using JWST/NIRISS slitless spectroscopy and reported similar trends. \citet{Ren2026} applied a similar approach to lensed galaxies from GLASS-JWST at $1.1<z<2.3$. In these studies, limited signal-to-noise ratios necessitated stacking galaxies in stellar mass bins, resulting in average profiles at H$\alpha$ and H$\beta$ derived for each mass bin.

This stacking approach, however, does not provide a complete view of dust attenuation: an averaged radial dust attenuation profile captures only the statistical trend across the population, while the galaxy-to-galaxy variation within a given stellar mass bin remains unconstrained. Integrated spectroscopy studies indeed find substantial scatter in dust attenuation at fixed stellar mass, indicating that the Balmer decrement is not a monotonic function of stellar mass \citep{maheson2023, sandles2024, Calzetti2013}. To address these limitations and to gain spatially resolved insight into dust attenuation, measurements of the Balmer decrement at the level of individual galaxies are therefore required.

In this work, we exploit deep space-based slitless spectroscopy from the CLEAR survey \citep{simons2023}, which combines targeted HST/WFC3 G102 and archival G141 grism observations. The 12-orbit depth of the G102 data enables high signal-to-noise measurements of the H$\beta$ emission line, which is intrinsically at least 2.86 times fainter than H$\alpha$. Using this dataset, we measure spatially resolved Balmer decrement profiles for 250 emission-line galaxies spanning the redshift range $0.6 < z < 1.6$. This allows us to derive dust attenuation gradients at the level of individual galaxies, with particular emphasis on the scatter in the Balmer decrement among systems of similar stellar mass. We further quantify the impact of dust on H$\alpha$ emission by correcting the observed H$\alpha$ profiles using the inferred dust attenuation.

This paper is organized as follows. In Sect.~\ref{sec:data}, we describe the data sources, sample selection, and analysis methods used to derive radial dust attenuation profiles at H$\alpha$. In Sect.~\ref{sec:results}, we present the main results of this study. In Sect.~\ref{sec:analysis_and_discussion}, we place our findings in the context of previous work and discuss the scatter in radial dust attenuation as well as the dust-corrected H$\alpha$ profiles. Finally, we summarize our results and outline future directions in Sect.~\ref{sec:summary}.

In our study, $\Lambda$CDM cosmology with $\Omega_m = 0.307$, $\Omega_\Lambda=$ $0.693$ and $H_0 = 67.7 \text{kms}^{-1}\text{Mpc}^{-1}$ is applied \citep{Planck2016}. All magnitudes quoted are in the AB system, and logarithms are in base 10.

\section{Data}
\label{sec:data}
We use data from the CANDELS Ly$\alpha$ Emission at Reionization survey \citep[CLEAR; GO-14227, PI: Papovich; ][]{simons2023}, a deep HST/WFC3-IR F105W/G102 imaging and slitless spectroscopic program comprising 12-orbit G102 observations across 12 pointings in the GOODS-South and GOODS-North fields \citep{Grogin2011, koekemoer2011}. In addition to the primary CLEAR observations, the dataset incorporates archival HST/WFC3 G102 and G141 grism observations from multiple overlapping programs, including GO-13420 (PI: Barro), GO-13779 (FIGS; PI: Malhotra), and GO/DD-11359 (ERS; PI: O’Connell) for G102, and GO-11600 (AGHAST; PI: Weiner), GO-12461 (SN Colfax; PI: Riess), GO-13871 (PI: Oesch), GO/DD-11359 (ERS; PI: O’Connell), GO-12099 (George, Primo), and GO-12177 (3D-HST; PI: van Dokkum) for G141. In total, we use 52 orbits of observations in the G102 grism and 76 orbits in the G141 grism. A detailed description of the supplementary data is presented in \citet{simons2023}. The combined targeted and archival spectra of the G102 and G141 grisms cover the wavelength range from 0.8 to 1.7 $\mu$m. For this work, it is key that the integration time in the G102 (bluer) grism is much longer than the integration in the (redder) G141 (see Fig.~5 in \citealt{simons2023}), making this dataset particularly suitable for studying the Balmer decrement, as the extra depth provided in the bluer G102 bandpass increases the signal-to-noise ratio (S/N) of the $\hb$ emission line, which is typically at least 2.86 times fainter than the $\ha$ emission line.

The HST/WFC3-IR grisms have a low spectral resolution ($R \sim 120$ at 1$\mu$m), but high spatial resolution (FWHM $\sim 0.128''$). As a result, the 2-dimensional spectra effectively capture spatially resolved images of the objects in emission lines, superimposed on the underlying dispersed stellar continuum spectrum. By subtracting a model of the continuum, we can produce a
resolved emission line map.

The versatility of the CLEAR survey is reflected in the wide range of science it has produced, covering stellar populations, star formation, ionization states, and metallicity in intermediate redshift galaxies \citep[e.g., ][]{jung2022, Matharu2022, eg1, eg2, eg3, eg4}. Particularly notable in the context of the current paper is the work of \citet{Matharu2022} using the CLEAR survey, which examined spatially resolved H$\alpha$ maps by stacking emission line maps. We compare our results to this work in Sect.~\ref{sec:analysis_and_discussion}.

The imaging and slitless spectroscopy are processed with the grism redshift \& line analysis software \texttt{grizli} \citep{grizli}. In brief, raw observations are pre-processed to remove instrumental artifacts and align the world coordinate system. \texttt{grizli} then creates a model of the contamination, extracts individual spectra, fits redshifts, and generates emission line maps by subtracting the best fit continuum and other fitted emission lines.
In addition to the CLEAR survey, this work also utilizes the following auxiliary data: the Chandra X-ray AGN-catalog \citep{chandra_gn, chandra_gs}, morphological parameters from \citet{re} (derived from \texttt{galfit} \citep{galfit} and F125W direct imaging), the photometric catalog from \citet{simons2023}, and the stellar mass and star formation rate estimates from \texttt{EAZY-py} SED fitting \citep{sfh2}, assuming a \citet{imf} initial mass function.

\subsection{H\texorpdfstring{$\alpha$}{alpha} and H\texorpdfstring{$\beta$}{beta} Emission Line Maps}
\label{sec:emission_line_maps}

A number of additional steps need to be applied to the $\ha$ and $\hb$ emission line maps to ensure the reliability of the Balmer decrement measurements. In this section, we describe how we remove [NII] contamination, and correct for the effects of the PSF. 

H$\alpha$ emission is blended with [NII], due to the low spectral resolution of both HST G102 and G141 grisms. [NII] contributes $\sim$5--30\% to the H$\alpha$ flux and varies as a function of stellar mass $M_{*}$ and redshift \citep{NII1, Faisst_2018, NII2, NII3}. Following previous works \citep[e.g.][]{Nelson2015, Matharu2023}, we use the \texttt{EAZY-py}-derived stellar masses \citep{simons2023}, and re-scale all H$\alpha$ emission
using the parameterization of the mass-metallicity relation from \citet{Zahid2014}.
Specifically, we adopt their relation at $z\sim1.55$ (their Eq.~6 and Table~2), which is calibrated with the N2 index of \citet{PP04}, and multiply the resulting [NII]$\lambda$6584/H$\alpha$ ratio by 4/3 to account for both of the blended [NII]$\lambda$6548 and $\lambda$6584 lines.
We report the impact of alternative [NII] corrections, including the redshift-dependent relation of \citet{Faisst_2018} and radial variations of [NII]/H$\alpha$ following the metallicity gradients of \citet{Simons2021}, in Sect.~\ref{sec:analysis1}.

Measuring spatially resolved Balmer decrements requires a spatial comparison between the H$\alpha$ and H$\beta$ emission line maps. Previous studies based on stacked emission-line data, often combining galaxies over a range of redshifts, generally had to work with less well-defined effective PSFs. Typical approaches involve joint fitting of empirical broadband PSFs convolved with S\'ersic modeling \citep{szomoru2012,Nelson2015,Matharu2023}. In contrast, since our analysis is carried out on individual galaxies, emission line maps are essentially monochromatic images taken at those specific wavelengths: the PSFs are more physically meaningful and better defined.

We mitigate the PSF mismatch between the H$\alpha$ and H$\beta$ emission line maps by PSF-matching to the longer wavelength. First we model the PSF for each $\ha$ or $\hb$ line map in the same way as the line maps are generated. We create monochromatic PSFs using \texttt{TINYTIM} for each grism visit with the corresponding unique detector position, position angle, and observed emission line wavelengths. These PSFs are then drizzled together with the same parameters as the emission line maps. Next, to correct for the PSF size differences between the two wavelengths, we construct a PSF-matching kernel. This kernel is computed via the quotient of the two PSFs in Fourier space \citep{psf_match1,psf_match2}. When computing matching kernels, low-pass filters are typically used to suppress high frequency numerical noise. In our work, we follow \citet{psf_match1} and apply a wide Hanning window function to the PSF spectrum. Finally, we convolve the $\hb$ line map with the matching kernel, to match the observed $\hb$ emission line to the $\ha$ PSF. We note that all measurements and analyses of radial trends in this work are performed in the H$\alpha$ PSF space, i.e. without correcting for the PSF. We briefly discuss the effect of the PSF on the radial profiles in Sect.~\ref{sec:analysis1}.

\begin{figure*}[t]
    \centering
    \includegraphics[width=1\linewidth]{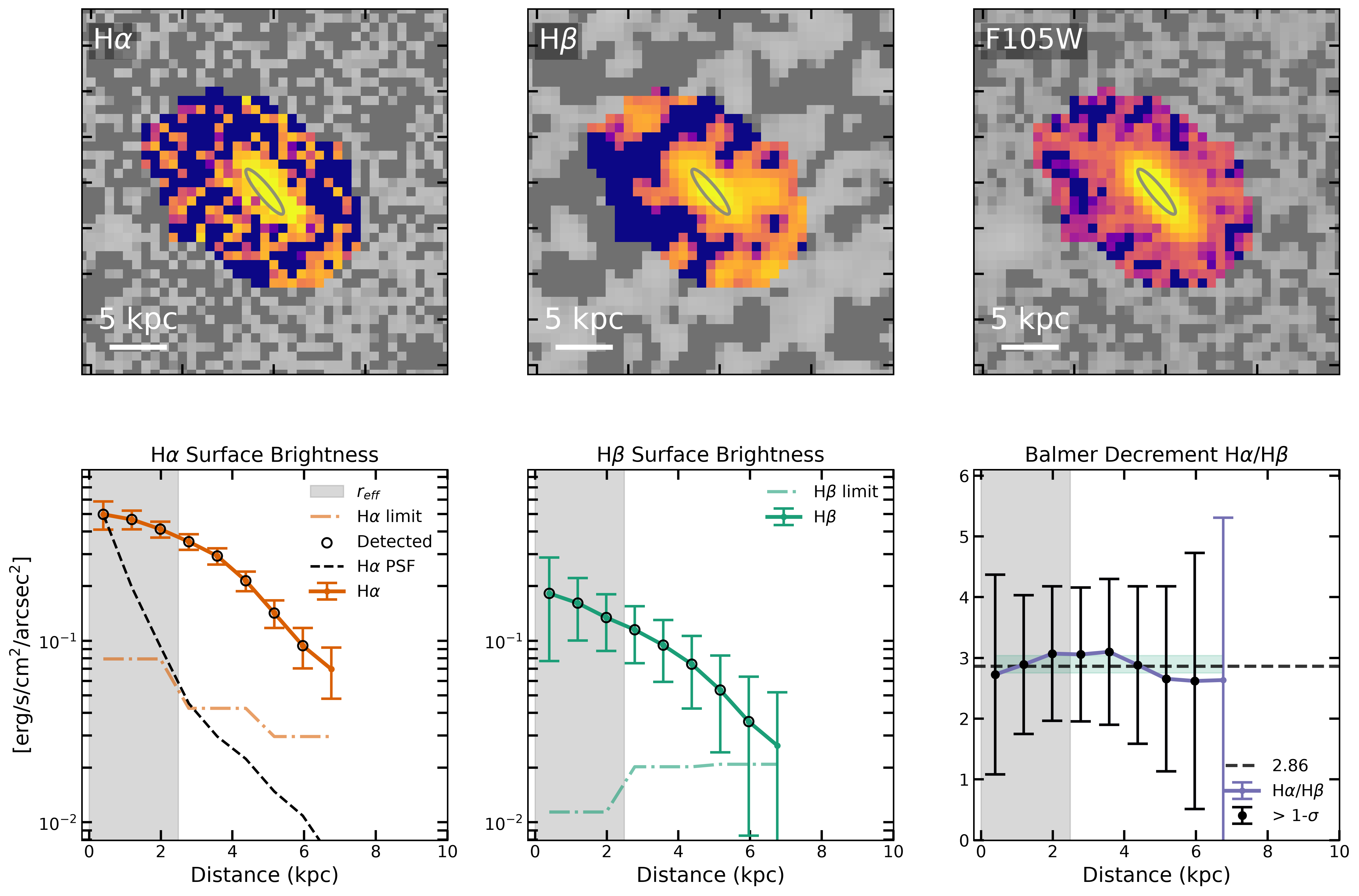}
    \caption{Top panels, from left to right: $\ha$, $\hb$ and F105W direct imaging of one example galaxy GN3-34529 in the selected sample. The gray ellipses in each panel denotes the half light radius and ellipticity of the S\'ersic fit \citep{re}. Bottom left and middle panel denotes the surface brightness radial profiles for $\ha$ and $\hb$ respectively. The colored error bars are measured profiles via concentric elliptical annuli photometry, while the dot-dashed lines indicate the 1$\sigma$ detection limits derived via $\texttt{sbcontrast}$. The black dashed line in the bottom left panel shows the $\ha$ PSF measured in the same annuli and scaled to the central annulus. The bottom right panel shows the Balmer decrement profile derived from the ratio of the two surface brightness profiles $\ha / \hb$ as purple error bars. The black dashed line marks the intrinsic dust-free Balmer decrement value of 2.86, and the green shaded region represents the range (2.75--3.04) of the intrinsic value suggested by \citet{osterbrock1} for electron temperatures of 5000--20000~K in typical HII regions. The black circles in all panels denote data points for which both the $\ha$ and $\hb$ measurements exceed the quadrature sum of the annular photometry error and the detection limits.}
    \label{fig:diagnostic plot}
\end{figure*}

\subsection{Emission Line Profiles}
\label{subsec:line-profiles}

Radial surface brightness profiles for both lines are derived via photometry in concentric apertures. We use the intrinsic morphology of each galaxy - its axis ratios and position angle -- from the F125W morphology catalog \citep{re} to construct concentric elliptical annuli at increments of 1 pixel in the semi-major axis. We perform aperture photometry with \texttt{photutils} \citep{photutils}, using the subpixel method ($6\times6$ sub-pixels per pixel) to account for pixels that are only partly covered by an annulus. For each annulus, we compute the emission line flux and normalize it by the annular area to obtain surface brightness. Throughout this process, we apply both bad pixel and segmentation masks from the \texttt{grizli} pipeline to restrict the flux measurements to pixels within the spatial extent of the galaxy.

Large scale variations in the images, as well as the spatial scale of the apertures, alter the detection depth of each annulus. To account for these effects, we employ \texttt{sbcontrast} \citep{sbcontrast} to compute an estimate of $1\sigma$ detection limit at each annulus. An example of our processing steps is shown in Fig.~\ref{fig:diagnostic plot}. The top row of the figure demonstrates the emission line maps in $\ha$ ([NII]-corrected) and $\hb$ (PSF-convolved) as well as the F105W image for one galaxy in our sample. The radial profile measurements (points with error-bars and dotted lines) as well as the computed detection limits (dot-dashed lines) are shown in the bottom left 2 panels. The resulting Balmer decrement profile is displayed in the rightmost panel. Only the solid black points, where both lines are detected at least $1\sigma$ level above the combined uncertainty of the annuli photometric error and detection limits, are used in our analysis.

\begin{figure*}[t]
    \centering
    \includegraphics[width=1\textwidth]{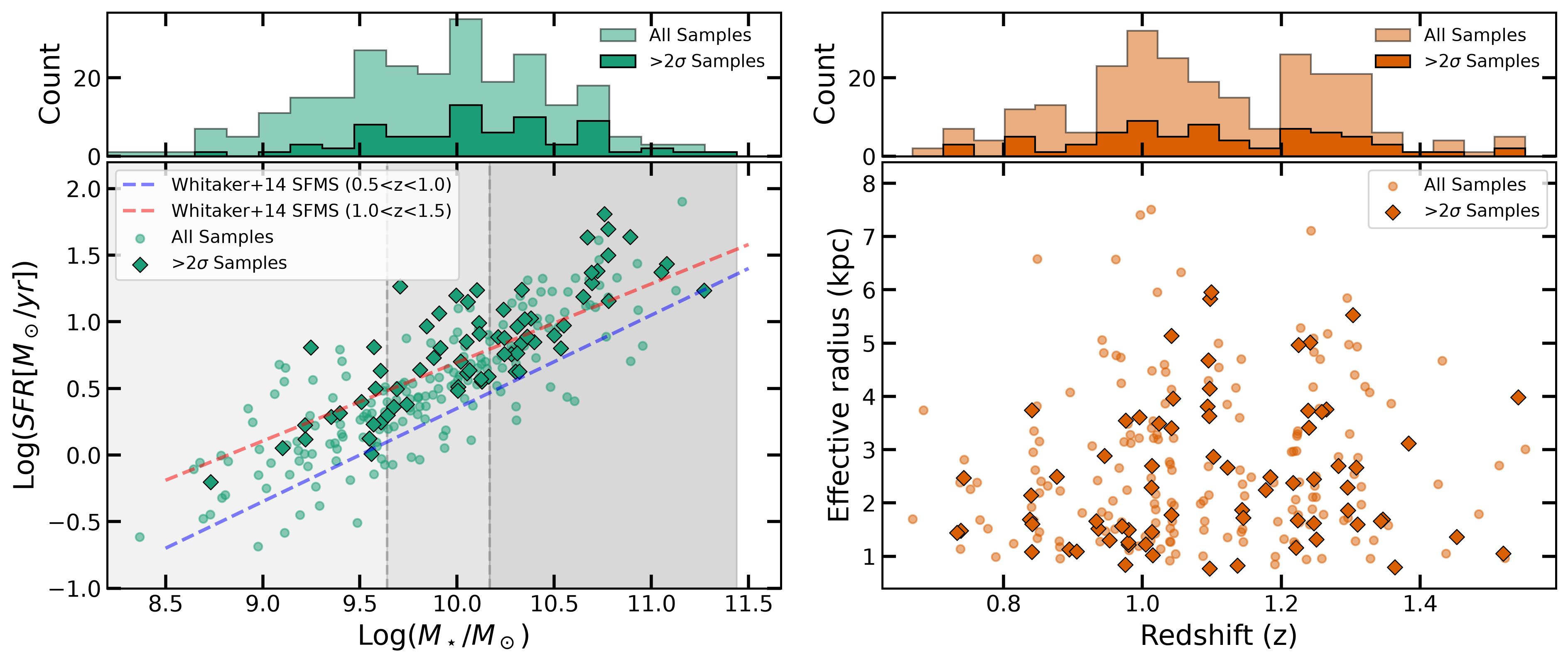}
    \caption{Physical properties
of the selected sample. The top left panel shows the mass distribution, and bottom left panel demonstrates the star formation main sequence (SFMS) as well as an empirical SFMS are adopted from \citet{Whitaker2014} as dashed lines, separated by redshifts ($0.5<z<1.0$) and ($1.0<z<1.5$). The gray scale in the background represents the 3 mass bins of this work. The top right panel shows the redshift distribution of the sample, and the bottom right panel shows the effective radius of the sample as a function of redshift. We highlight all $> 2 \sigma$ sample with darker color and diamond marker in all panels. }
    \label{fig:sample_properties}
\end{figure*}

\subsection{Sample Selection}
\label{sec:sample_selection}
To construct an ensemble of star-forming galaxies with robust spatially resolved H$\alpha$ and H$\beta$ emission-line features, we applied a multi-stage selection process to the full CLEAR dataset.

First, we filter the full CLEAR catalogs to remove uncertain measurements. Specifically, we remove sources with negative values of the effective radii and sources flagged with a bad \texttt{galfit} fit provided by \citet{re}. We additionally exclude objects with negative stellar mass, SFR, and redshift. This procedure excludes 12.96\% of the 6048 objects in the all-catalog cross-matched dataset. We then select galaxies with non-zero integrated $\ha$ and $\hb$ fluxes (1442 galaxies). X-ray–loud AGNs are excluded by cross-matching with sources flagged as AGNs in the Chandra Deep Field Survey catalogs \citep[][ for GOODS-N and GOODS-S, respectively]{chandra_gn, chandra_gs}, adopting a 1 arcsec matching radius. We identify and exclude 57 AGN. The resulting sample consists of 1385 sources for which we fit radial emission line profiles as described in Sect.~\ref{subsec:line-profiles}.

We identify significant detections based on the extracted radial emission-line profiles and corresponding detection limits (Sect.~\ref{subsec:line-profiles}). We require that within two effective radii (2$r_{\text{eff}}$), at least two annuli have both $\ha$ and $\hb$ measurements 1$\sigma$ above the combined uncertainty of the annuli photometric error and the derived detection threshold from \texttt{sbcontrast}. There is no requirement that the annuli are consecutive. This selection procedure yields a sample of 371 galaxies.
We note that applying a stricter criterion - i.e. requiring at least three consecutive annuli lying 1$\sigma$ above the combined error within $2\times r_{\text{eff}}$ - reduces the number of low-mass galaxies more strongly (41\% versus 21\% in the high-mass bin) due to their smaller spatial scale. 

Finally, the emission-line maps of all selected galaxies are visually inspected to manually exclude objects with potential issues not captured in the previous steps. We identify 99 galaxies with significant artifacts (residual contamination, maps on the edge of the detector, etc.) in H$\alpha$ or H$\beta$ emission line maps and exclude them. Potential mergers, 16 sources where the F105W direct image shows two galaxies within the same segmentation map, are also excluded. Finally, 6 galaxies displaying broad emission lines (e.g., from broad-line regions) that are not identified in our X-ray selection were also excluded.

The final sample contains 250 galaxies, spanning a redshift range of $0.6<z<1.6$ and a mass range from $8.2<log(M_*/M_\odot)<11.4$.
In addition to the main selection, we also define a high-S/N subsample by further selecting sources for which at least 2 annuli measurements lie 2$\sigma$ above the
combined error of annuli photometry
and the detection limit. This yields a subset of 71 galaxies.

Figure~\ref{fig:sample_properties} demonstrates the physical properties of the full sample as well as the high S/N subset. We present the star formation as a function of mass (star formation main sequence) in the left panel and the effective radius vs. redshift in the right panel. Our sample clearly lies on the star forming main sequence as it is selected on emission lines. The median stellar mass of the sample is $\log(M_*/M_\odot)=9.94$. The lack of galaxies at the low mass end is due to selection bias and resolution. The requirement that at least two annuli are above the background biases against both faint and small/compact sources. Stacked and integrated studies are better able to probe this regime. The median redshift of the sample is 1.09. The redshift range is limited by the requirement that both lines fall within the combined G102+G141 bandpass. Structure in redshift space is likely a reflection of variations in the spatial distribution of galaxies along the line of sight rather than a selection effect.

\section{Results}
\label{sec:results}
\begin{figure*}[t]
    \centering
    \includegraphics[width=1\linewidth]{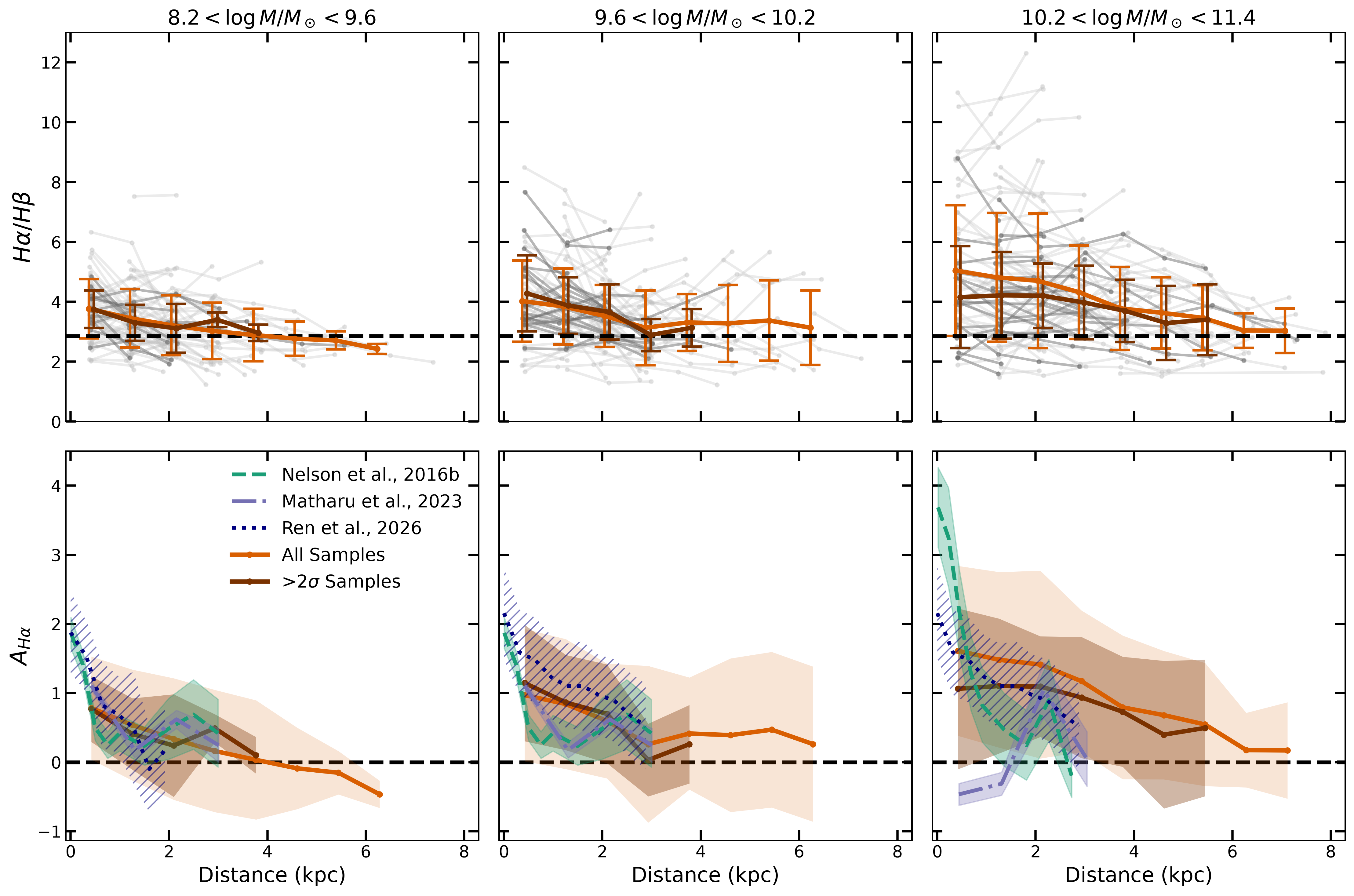}
    \caption{Spatially resolved Balmer decrement (top) and the derived dust attenuation towards H$\alpha$ (bottom) as a function of radius.
    The orange and dark red solid lines are unweighted mean profiles within radial bins for the whole sample and high-S/N subset. Error bars (top) and shaded bands (bottom) show one standard deviation on these measurements.
    Each gray curve in the top panel represent measurements of individual galaxies. The dashed horizontal line in the top panel indicates the theoretical dust-free value of 2.86. In the bottom panel, we also include results from \citet{Matharu2023} as dot-dashed purple curve, \citet{Nelson2015} as dashed green curve and \citet{Ren2026} as dotted dark blue curve with hatched band for comparison, with mass bins that most closely match our own.}
    \label{fig:spatially_resolved_profile}
\end{figure*}

In this section, we present the main results of this work. To facilitate comparison with previous studies, we first show radial Balmer decrement profiles — both for individual galaxies and averages — as a function of physical radius in Sect.~\ref{sec:result1}.
Because galaxies within a given stellar mass bin are more naturally compared in units of effective radius, we also construct normalized radial profiles for individual sources; these profiles and their associated scatter are presented in Sect.~\ref{sec:result2}. Finally, we use the radial dust attenuation profile at H$\alpha$ of each galaxy to correct its observed H$\alpha$ emission-line profile for dust attenuation. These results are
described in Sect.~\ref{sec:results3}.

As described in Sect.~\ref{sec:sample_selection}, we have constructed two samples: the full sample of 250 galaxies, selected with a 1$\sigma$ detection criterion, and a high-S/N subset of 71 galaxies, selected with a 2$\sigma$ detection criterion. Throughout the following sections, unless otherwise specified, all quoted values and conclusions refer to the full sample. When the corresponding measurements for the high-S/N subset are also provided, they are given in square brackets after the full-sample values.

All uncertainties quoted for mean values are the standard deviations of the individual measurements in each radial bin to reflect the galaxy-to-galaxy scatter. For all linear fits, the quoted uncertainties of the best-fit parameters are determined from the covariance matrix of the fit.%

\subsection{Spatially Resolved Dust Attenuation}
\label{sec:result1}

As described in Sect.~\ref{subsec:line-profiles}, we compute the spatially resolved Balmer decrement profile of each galaxy by dividing the radial H$\alpha$ and H$\beta$ profiles. Only measurements $1\sigma$ above the combined error of annuli photometry and the detection limit of both emission line profiles are retained.

Individual measurements are grouped into three bins of stellar mass, such that each mass bin contains approximately the same number of galaxies. The adopted mass bins are: $\log(M_*/M_\odot) = [8.2 , 9.6]$, $[9.6 , 10.2]$, and $[10.2 , 11.4]$, each comprising 83, 83 and 84 galaxies for the full sample. This binning scheme further yields [15, 24, 32] galaxies for the high-S/N subset.
The corresponding median masses for these bins are $\log(M_*/M_\odot)$ = 9.34, 9.93, and 10.47 for the whole sample, and [9.51], [10.00] and [10.52] for the high S/N subset.
The individual measurements of the Balmer decrement in these three mass bins are shown in Fig.~\ref{fig:spatially_resolved_profile} (top row, lighter gray lines for the whole sample and darker gray lines for the high-S/N subset).

We estimate the dust attenuation at H$\alpha$ from the Balmer decrement following standard calibrations \citep{osterbrock1, Calzetti2000, Nelson2015, Matharu2023, Momcheva2013}. Specifically, we compare the observed H$\alpha$/H$\beta$ ratio to the intrinsic Case~B recombination value ($(\text{H}_\alpha / \text{H}_\beta) = 2.86$) to infer the Balmer excess and convert this to an attenuation at H$\alpha$ using an assumed dust attenuation law. For consistency with previous work, we adopt the \citet{Calzetti2000} attenuation curve.

We construct mean radial dust attenuation profiles for each stellar mass bin, shown in the bottom panels of Fig.~\ref{fig:spatially_resolved_profile}. Because the galaxies span a range of redshifts, we bin the individual attenuation profiles in fixed physical radial intervals of 0.83~kpc, corresponding approximately to the physical scale of one pixel at the median redshift of the sample. We then compute the unweighted mean and standard deviation of H$\alpha$/H$\beta$ and convert them to $A_{\mathrm{H}\alpha}$ in each radial bin. In each bin, the profiles extend to approximately two effective radii (see also Sect.~\ref{sec:result2}).

For comparison, in Fig.~\ref{fig:spatially_resolved_profile} we also include results from the works of \citet{Nelson2015} (green dashed lines), \citet{Matharu2023} (purple dot-dashed lines) and \citet{Ren2026} (dark blue dotted lines). Because these previous studies adopted different stellar-mass binning schemes, we select the bins that overlap most closely with our own. Specifically, we use the $\log(M_\star/M_\odot) = [9.2, 9.8]$ bin from \citet{Nelson2015} and the $\log(M_\star/M_\odot) = [9.0, 10.0]$ bin from \citet{Matharu2023}, which provide the largest overlap with our low- and intermediate-mass bins. For our highest-mass bin, the most comparable ranges are $ \log(M_\star/M_\odot) = [9.8, 11] $ from \citet{Nelson2015} and $ \log(M_\star/M_\odot) = [10, 11] $ from \citet{Matharu2023}. For \citet{Ren2026}, we use the $\log(M_\star/M_\odot) = [8.5, 9.5]$ bin for our low-mass bin and the $\log(M_\star/M_\odot) = [9.5, 11]$ bin for our intermediate- and high-mass bins.

The derived mean radial dust attenuation profiles at H$\alpha$, $A(H\alpha)$ show increasing values from the low- to high-mass bins, although the difference between the low- and intermediate-mass bins is not significant. The lowest-mass bin exhibits the weakest overall dust attenuation.
The central mean attenuation rises from $0.78 \pm 0.75$ [$0.77 \pm 0.48$]~mag in the low mass bin, to $0.97 \pm 0.96$ [$1.15 \pm 0.84$]~mag in the intermediate-mass bin, to $1.61 \pm 1.23$ [$1.06 \pm 1.16$]~mag in the highest-mass bin. These trends are in agreement with prior work.

We further quantify the statistical trend of the attenuation profiles by fitting an unweighted linear curve to each of the derived mean curves. The resulting slopes and intercepts are summarized in Table~\ref{tab:linear_fits_kpc}. We find that the best fit intercepts increase with stellar mass, from $0.79 \pm 0.05$ [$0.72 \pm 0.17$]~mag in the lowest-mass bin to $1.79 \pm 0.06$ [$1.26 \pm 0.10$]~mag in the highest-mass bin, although the difference between the low- and intermediate-mass bins is not significant. The slope does not change significantly with stellar mass, from $-0.19 \pm 0.01$~mag\,kpc$^{-1}$ in the lowest-mass bin to $-0.24 \pm 0.01$~mag\,kpc$^{-1}$ in the highest-mass bin. The high-S/N profiles extend only to $\sim$4--5~kpc, compared with $\sim$6--7~kpc for the full sample, because annuli above $2\sigma$ are concentrated in the inner regions of the galaxies. Their slopes are consistent with each other within the uncertainties.

\begin{table}[ht]
    \centering
    \caption{Linear fits to the mean $A(\mathrm{H}\alpha)$ profiles shown in Fig.~\ref{fig:spatially_resolved_profile}. ``All'' refers to fits using the whole sample; ``$>2\sigma$'' refers to fits restricted to the high S/N subsample using only the annuli in which both lines are detected above $2\sigma$ significance, as described in Sect.~\ref{sec:sample_selection}. The fits are unweighted, and the uncertainties are determined from the covariance matrix of the fit (see Sect.~\ref{sec:results}).}
    \label{tab:linear_fits_kpc}
    \begin{tabular}{llcc}
    \hline\hline
    Mass bin & Sample & Slope [mag\,kpc$^{-1}$] & Intercept [mag] \\
    \hline
    Low & All & $-0.193 \pm 0.012$ & $+0.790 \pm 0.047$ \\
    Low & $>2\sigma$ & $-0.150 \pm 0.070$ & $+0.715 \pm 0.168$ \\
    Mid & All & $-0.202 \pm 0.052$ & $+1.040 \pm 0.126$ \\
    Mid & $>2\sigma$ & $-0.311 \pm 0.081$ & $+1.251 \pm 0.195$ \\
    High & All & $-0.237 \pm 0.014$ & $+1.786 \pm 0.062$ \\
    High & $>2\sigma$ & $-0.148 \pm 0.030$ & $+1.264 \pm 0.100$ \\
    \hline\hline
    \end{tabular}
\end{table}

\subsection{Normalized Attenuation Profiles and Scatter}
\label{sec:result2}
\begin{figure*}[t]
    \centering
    \includegraphics[width=1.0\linewidth]{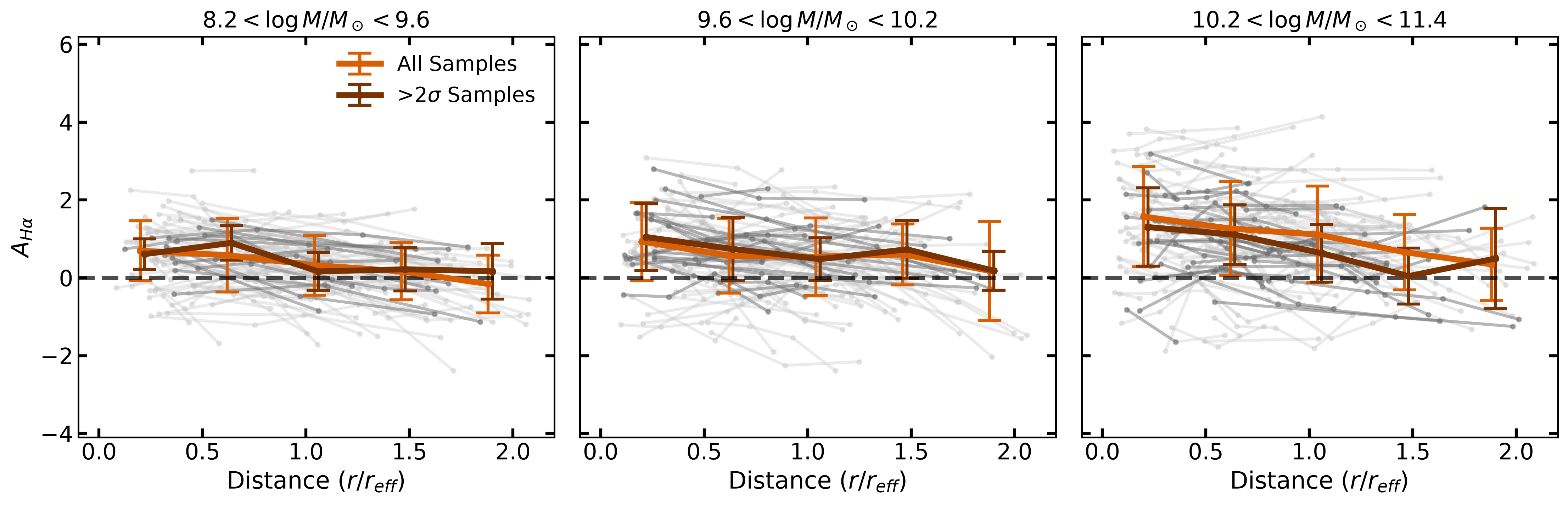}
    \caption{Mean dust attenuation curve as a function of galactic effective radius $r_{eff}$.
    The orange and dark red solid lines are unweighted mean profiles within radial bins for the whole sample and high-S/N subset respectively. Error bars show one
    standard deviation on these measurements.
    The gray curves represent measurements of individual galaxies. The dashed horizontal black line indicates the zero dust attenuation level.}
    \label{fig:spatially_resolved_profile_re}
\end{figure*}

Even though mass and size are correlated \citep[e.g.,][]{2014ApJ...788...28V}, each bin in our sample contains a range of effective radii. A more physically motivated approach would be to normalize the attenuation profiles for each galaxy by its effective radius. We use the morphology data from \citet{re}. Each radial profile is normalized by the effective semi-major axis, $r_{\mathrm{eff}}$, measured from the F125W imaging \citep{re}, since this band lies in the midpoint of the wavelength range covered by the G102 and G141 grisms used in this work.
The results for the individual profiles are shown in Fig.~\ref{fig:spatially_resolved_profile_re} (gray lines). We bin the profiles in radial intervals of 0.4\,$r_{\mathrm{eff}}$ and compute the mean attenuation profile and its standard deviation (Fig.~\ref{fig:spatially_resolved_profile_re}, orange line). We plot the mean Balmer decrement curve out to two effective radii, which corresponds to $\sim$90\% of the total flux for the average S\'ersic index of our sample ($n\sim 1.4$).

Overall, the normalized attenuation curves show central attenuation similar to that of the unnormalized radial profiles shown in Fig.~\ref{fig:spatially_resolved_profile}. We confirm an increase in dust attenuation with galaxy stellar mass. In the central regions, the mean dust attenuation rises from $0.70 \pm 0.77\ [0.61 \pm 0.39]$~mag in the lowest-mass bin to $1.57 \pm 1.29 \ [1.30 \pm 1.01]$~mag in the highest-mass bin. In the intermediate-mass bin, the profiles are, on average, only weakly attenuated ($A_{\mathrm{H}\alpha} = 0.54 \pm 1.00\ [0.48 \pm 0.55]$~mag)
at $\sim$1 effective radius, whereas the high-mass bin shows a more extended profile with attenuation gradually declining out to approximately two effective radii.

We again perform linear fitting to the mean curves as described in Sect.~\ref{sec:result1}, with the results summarized in Table~\ref{tab:linear_fits_re}. We find that the central attenuation increases with stellar mass in both the full sample and the high-S/N subset, rising from $0.85 \pm 0.06$ [$0.85 \pm 0.31$]~mag in the lowest-mass bin to $1.76 \pm 0.07$ [$1.62 \pm 0.15$]~mag in the highest-mass bin. The slope is consistent between the low- and intermediate-mass bins ($-0.51 \pm 0.05$ [$-0.45 \pm 0.32$]~mag\,$r_{\mathrm{eff}}^{-1}$ and $-0.35 \pm 0.11$ [$-0.29 \pm 0.22$]~mag\,$r_{\mathrm{eff}}^{-1}$, respectively), but it becomes significantly steeper in the high-mass bin, reaching $-0.73 \pm 0.06$ [$-1.01 \pm 0.15$]~mag\,$r_{\mathrm{eff}}^{-1}$.

\begin{table}[ht]
    \centering
    \caption{Linear fits to the mean $A(\mathrm{H}\alpha)$ profiles as a function of normalized radius $r/r_{\mathrm{eff}}$, shown in Fig.~\ref{fig:spatially_resolved_profile_re}. ``All'' refers to fits using the whole sample; ``$>2\sigma$'' refers to fits restricted to the high S/N subsample, as described in Sect.~\ref{sec:sample_selection}. For the $>2\sigma$ profiles, the outermost radial bin is excluded. Fits and uncertainties as in Table~\ref{tab:linear_fits_kpc}.}
    \label{tab:linear_fits_re}
    \begin{tabular}{llcc}
    \hline\hline
    Mass bin & Sample & Slope [mag\,$r_{\mathrm{eff}}^{-1}$] & Intercept [mag] \\
    \hline
    Low & All & $-0.506 \pm 0.046$ & $+0.854 \pm 0.056$ \\
    Low & $>2\sigma$ & $-0.452 \pm 0.317$ & $+0.852 \pm 0.305$ \\
    Mid & All & $-0.350 \pm 0.114$ & $+0.932 \pm 0.138$ \\
    Mid & $>2\sigma$ & $-0.287 \pm 0.224$ & $+0.991 \pm 0.215$ \\
    High & All & $-0.728 \pm 0.059$ & $+1.755 \pm 0.071$ \\
    High & $>2\sigma$ & $-1.014 \pm 0.150$ & $+1.624 \pm 0.145$ \\
    \hline\hline
    \end{tabular}
\end{table}

\begin{figure}[ht]
    \centering
    \includegraphics[width=1\linewidth]{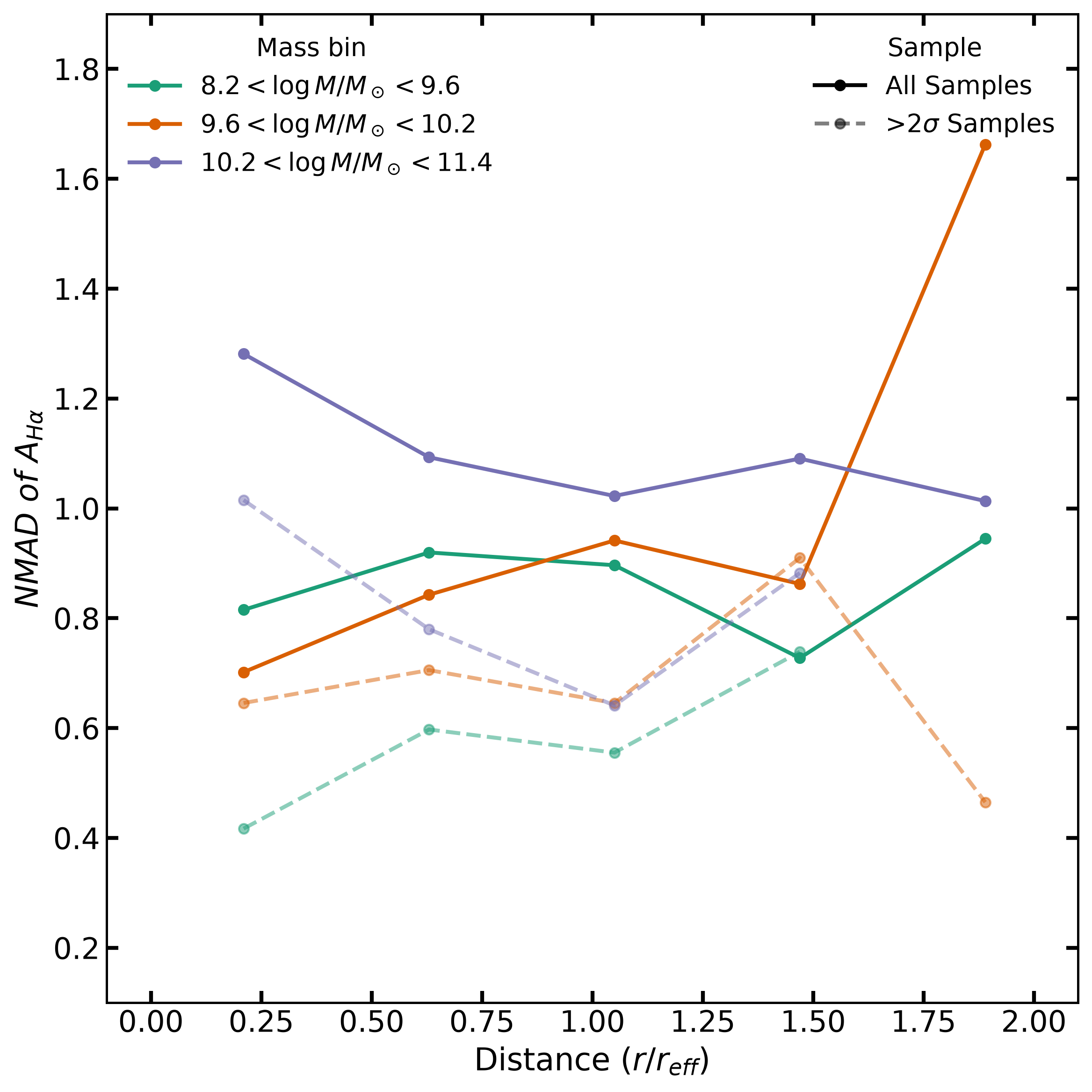}
    \caption{The radial scatter of dust attenuation of 3 mass bins as a function of effective radius $r_{eff}$, measured as the normalized median absolute deviation (NMAD) of $A_{\mathrm{H}\alpha}$ in each radial bin; radial bins with fewer than five galaxies are not shown. The solid lines correspond to the scatter of the whole sample, and dashed lines represent the high S/N subset.}
    \label{fig:scatter_re}
\end{figure}

Both Figs.~\ref{fig:spatially_resolved_profile} and \ref{fig:spatially_resolved_profile_re} show differences in the scatter of dust attenuation profiles within each mass bin. In order to explore potential underlying trends in this scatter, we further examine the scatter of $A_{\mathrm{H}\alpha}$ in each radial bin. We adopt the normalized median absolute deviation (NMAD) as the estimator of the scatter, as it is resistant to outliers, and only consider radial bins with at least five galaxies. %
We present the radial scatter of dust attenuation in Fig.~\ref{fig:scatter_re}.

The scatter in dust attenuation is largest in the high-mass bin, while the low- and intermediate-mass bins are comparable. Within $\sim 1.5$ effective radius, the high-mass bin consistently shows the largest scatter compared to the low- and intermediate-mass bins. In the full sample, the central scatter is comparable in the low- and intermediate-mass bins at 0.82~mag and 0.70~mag respectively, then rises to 1.28~mag in the high-mass bin. In the high-mass bin, the scatter also exhibits a radial dependence: it is highest in the central regions, where galaxies exhibit the largest variation of attenuation, and decreases to 1.0--1.1~mag at larger radii. In contrast, the scatter in the low- and intermediate-mass bins shows no clear radial trend, ranging from 0.70 to 0.94~mag within $\sim$1.5 effective radii.

We find a similar mass dependence of the scatter in the high S/N subsample, although the scatter in the high-mass bin is noticeably lower at the central radius bin, with a value of [1.02]~mag, compared with [0.42] and [0.65]~mag in the low- and intermediate-mass bins. The radial trend in scatter is likewise similar to that of the full sample in the high-mass bin, with scatter declining towards larger radii (from 1.02 to 0.64--0.88~mag), so that at $\sim$0.5--1.5 effective radii the three mass bins show comparable scatter (0.56--0.91~mag). 

\subsection{Dust Corrected \texorpdfstring{$\ha$}{Hα} profiles and Star Formation}
\label{sec:results3}

\begin{figure*}[htbp]
    \centering
    \includegraphics[width=1\linewidth]{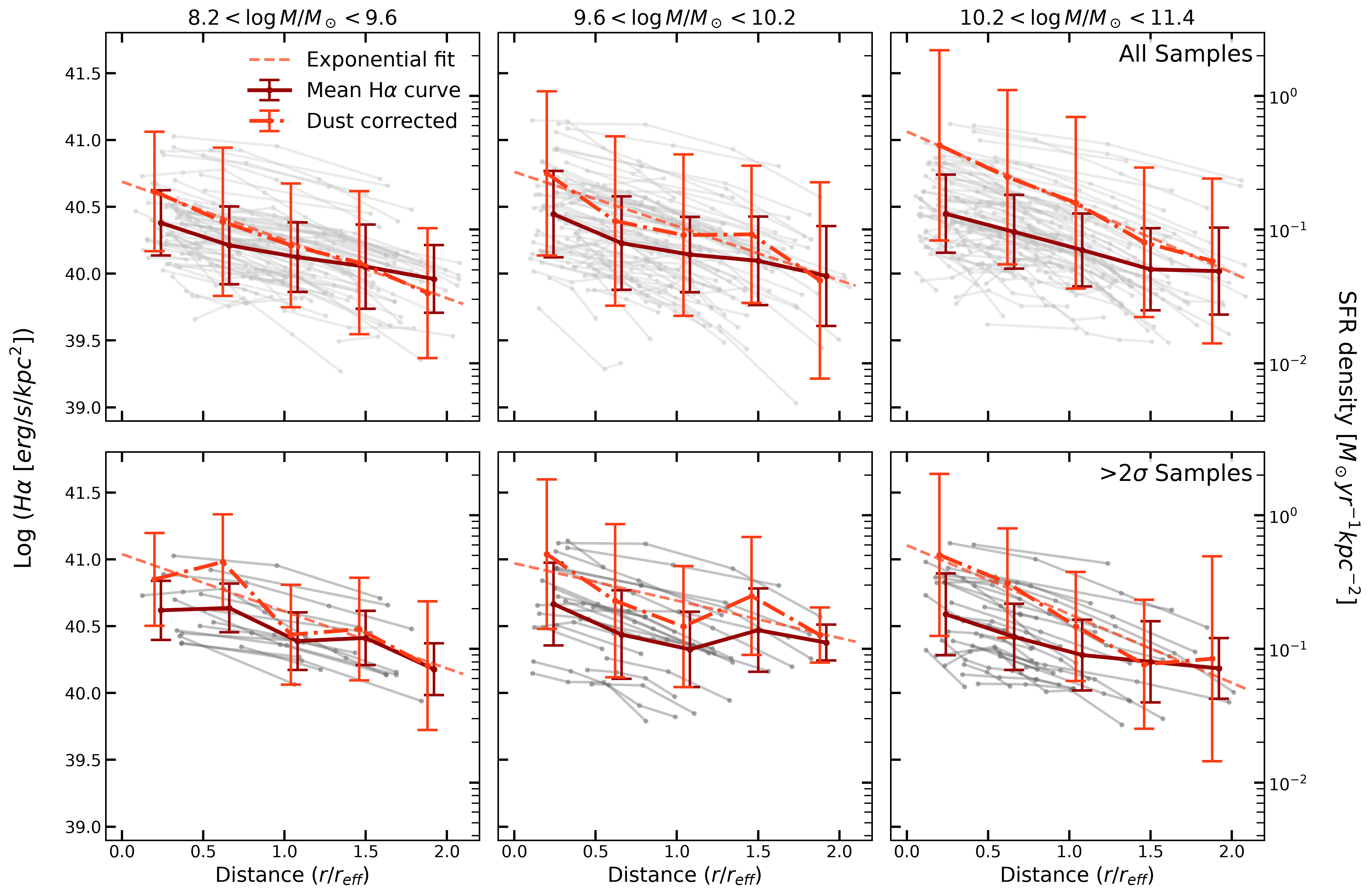}
    \caption{Comparison of dust attenuated and dust corrected H$\alpha$ profiles across different mass bins. The dark red lines represent the unweighted mean $\ha$ surface brightness profiles for each mass bin, while the light red lines are the mean $\ha$ curve after dust correction. The error bars are the
    standard deviation of the measurements in each radial bin. The right-hand side y-axis of each panel shows the corresponding rescaling to SFR density via the Kennicutt SFR calibration \citep{Kennicutt1998}, assuming a Chabrier initial mass function \citep{imf}.}
    \label{fig:sb_correction}
\end{figure*}

We utilize the derived attenuation curves to correct the $\ha$ line flux via \citet{Kennicutt1998}:

$$
    \Sigma^{corr}_{\ha}(r) = \Sigma^{obs}_{\ha}(r) \times 10^{0.4 \cdot A_{\ha}(r)} \text{,}
$$

\noindent where $\Sigma^{obs}_{\ha}(r)$ and $\Sigma^{corr}_{\ha}(r)$ are the observed and dust-corrected $\ha$ surface brightness profiles, respectively. $A_{\ha}(r)$ is the dust attenuation towards $\ha$ derived in Sect.~\ref{sec:result2}. We correct the $\ha$ radial profiles for each galaxy individually, using its own dust profile. We then follow the same radius binning scheme as described in Sect.~\ref{sec:result2} to construct the mean surface brightness profile, both with and without dust correction. The results are shown in Fig.~\ref{fig:sb_correction}.

In Fig.~\ref{fig:sb_correction}, we present the individual $\ha$ radial profiles (gray curves), the mean observed $\ha$ profiles (dark red solid lines), and the dust-corrected $\ha$ surface brightness profiles (light red dot-dashed lines). We also convert the H$\alpha$ surface brightness to SFR density via the Kennicutt calibration \citep{Kennicutt1998}, assuming a Chabrier initial mass function (\citealt{imf}). These values are shown along the right-hand axis of Fig.~\ref{fig:sb_correction}.

Prior to the dust correction, all three bins show central peak in the $\ha$ surface brightness and a negative slope towards larger radii. The central values prior to correction are consistent across all 3 mass bins within the errors. After dust correction, the profiles exhibit a central value of $\ha$ surface density that increases with stellar mass, as expected from the stronger attenuation in more massive galaxies.

We fit exponential functions to the dust-corrected profiles in each mass bin, equivalent to a linear fit to $\log \Sigma_{\ha}$ as a function of $r/r_{\mathrm{eff}}$. The best-fit slopes and central intercepts for both samples are summarized in Table~\ref{tab:ha_exp_fits_re}. The exponential slopes of the dust-corrected $\ha$ profiles are consistent across all mass bins, with values of $-0.44 \pm 0.02$~dex/$r_{\mathrm{eff}}$ in the low-mass bin, $-0.41 \pm 0.09$~dex/$r_{\mathrm{eff}}$ in the intermediate-mass bin, and $-0.53 \pm 0.03$~dex/$r_{\mathrm{eff}}$ in the high-mass bin. The central intercepts, however, increase with stellar mass, rising from $40.69 \pm 0.03$ in the low-mass bin to $41.06 \pm 0.03$ in the high-mass bin (in log $\Sigma_{\ha}$ [erg\,s$^{-1}$\,kpc$^{-2}$]), although the difference between the low- and intermediate-mass bins is not significant.

\begin{table}[ht]
    \centering
    \caption{Exponential fits to the mean dust-corrected $\ha$ surface brightness profiles as a function of normalized radius $r/r_{\mathrm{eff}}$, shown in Fig.~\ref{fig:sb_correction}. Slopes and intercepts are in units of $\log \Sigma_{\ha}$ [erg\,s$^{-1}$\,kpc$^{-2}$]. ``All'' refers to fits using the whole sample; ``$>2\sigma$'' refers to fits restricted to the high S/N subsample, as described in Section~\ref{sec:sample_selection}. Fits and uncertainties as in Table~\ref{tab:linear_fits_kpc}.}
    \label{tab:ha_exp_fits_re}
    \begin{tabular}{llcc}
    \hline\hline
    Mass bin & Sample & Slope [dex/$r_{\mathrm{eff}}$] & Intercept [dex] \\
    \hline
    Low & All & $-0.436 \pm 0.022$ & $+40.688 \pm 0.027$ \\
    Low & $>2\sigma$ & $-0.427 \pm 0.125$ & $+41.038 \pm 0.151$ \\
    Mid & All & $-0.405 \pm 0.086$ & $+40.761 \pm 0.104$ \\
    Mid & $>2\sigma$ & $-0.279 \pm 0.128$ & $+40.970 \pm 0.154$ \\
    High & All & $-0.528 \pm 0.028$ & $+41.063 \pm 0.034$ \\
    High & $>2\sigma$ & $-0.514 \pm 0.088$ & $+41.105 \pm 0.106$ \\
    \hline\hline
    \end{tabular}
\end{table}

\section{Analysis and Discussion}
\label{sec:analysis_and_discussion}
In the previous section, we presented the main results from our work, including the spatially resolved dust attenuation profiles as a function of physical and normalized radius, as well as the dust corrected star-formation profiles we can derive based on this dust attenuation. In this section, we provide a more detailed analysis of these findings and compare them to the literature.

\subsection{The Build-Up of Central Dust with Stellar Mass}
\label{sec:analysis1}
Our results show that the dust attenuation at H$\alpha$ increases with stellar mass in both the full and high-S/N samples. In Fig.~\ref{fig:spatially_resolved_profile}, the radial dust attenuation profiles exhibit negative slopes that become steeper with increasing mass, although the trend is not statistically significant. Low-mass galaxies display weak attenuation ($\lesssim 1$~mag)%
, whereas the highest-mass systems ($\log M_\star/M_\odot \sim 10.2$--11.4) reach a central attenuation of $A_{\mathrm{H}\alpha} = $ $1.61 \pm 1.23\ [1.06 \pm 1.16]$~mag.

Our derived mean attenuation curves as a function of physical radius (Fig.~\ref{fig:spatially_resolved_profile}) are consistent with previous spatially resolved studies based on slitless spectroscopy and IFU observations \citep{Nelson2015, Nelson2016, Tacchella2018, Matharu2023, Ren2026}. In particular, our central attenuation values in Fig.~\ref{fig:spatially_resolved_profile} fall within $1\sigma$ scatter of the results of \citet{Nelson2015} and \citet[][]{Ren2026}.

While there is overall agreement, we systematically recover lower central attenuation than the \citet{Nelson2015} and \citet{Ren2026} results, in particular within the central $\sim$0.4~kpc, which we do not resolve. This difference may be due in part to a mismatch between the mass ranges of the bins and the mass distribution within the bins. Another reason for the difference may arise from methodological choices: we apply PSF cross-matching and measure profiles in the H$\alpha$ PSF space, whereas \citet{Nelson2015}, \citet{Matharu2023} and \citet{Ren2026} correct their stacked maps for the PSF following \citet{szomoru2013}, which concentrates surface brightness towards the center and thus increases the inferred central attenuation. This likely drives the apparent central steepness of their profiles, whereas we see shallower gradients and extended profiles. 
    Previous studies of metallicity gradients, which are also derived from emission-line ratios, found that measurements in the PSF space flatten the radial gradients and lower the central values \citep{Wuyts2016, Belfiore2017, Acharyya2020}. Following \citet{Belfiore2017}, we restrict the analysis to the 117 galaxies resolved with $r_{\mathrm{eff}} > 2\,\mathrm{FWHM}_{\mathrm{PSF}}$, which steepens the slope of the high-mass bin from $-0.73 \pm 0.06$ to $-0.96 \pm 0.06$~mag\,$r_{\mathrm{eff}}^{-1}$, as expected if the PSF flattens the profiles, while in the low- and intermediate-mass bins the slopes become slightly flatter and the intercepts slightly lower, by less than 0.2~mag, and the high-mass intercept is nearly unchanged; all other fits are comparable with the full-sample fits (Table~\ref{tab:linear_fits_re}) within $0.6\sigma$.

Comparison with \citet[][Fig.~\ref{fig:spatially_resolved_profile}]{Matharu2023} shows good agreement in the low- and intermediate-mass bins, while their highest-mass bin exhibits suppressed central attenuation relative to our results, differing at the $\sim2\sigma$ level. They suggest that residual systematics in data reduction and lower signal-to-noise ratios may contribute to this behavior. The high-mass profile of \citet{Ren2026} does not show such a suppression, suggesting that it is not a general feature of massive star-forming galaxies. Further investigation of dust attenuation in this mass bin will be possible with archival and future JWST observations.

Different [NII] corrections may impact the measured attenuation. Adopting the relation of \citet{Faisst_2018} as in \citet{Ren2026}, instead of \citet{Zahid2014}, lowers our central attenuation by 0.20--0.26~mag in all three mass bins but only affects the high-mass slope by $-0.04$~mag\,$r_{\mathrm{eff}}^{-1}$, leaving the other slopes nearly unchanged. This may partly explain the discrepancies in central mean attenuation between studies, but since we recover a lower and flatter attenuation curve with \citet{Zahid2014}, the differences are more likely driven by other effects, e.g. the PSF treatment and the mismatch between the mass bins discussed above. Evaluating \citet{Faisst_2018} further at the redshift of each galaxy leaves the mean profiles nearly unchanged, by at most 0.02~mag.

We also test the effect of radial variations in metallicity on the [NII] correction. \citet{Simons2021} measured the gas-phase metallicity gradients of 73 galaxies that overlap with our sample. For these galaxies, we convert the measured metallicity gradient into a radial gradient of [NII]/H$\alpha$ with the N2 calibration of \citet{PP04} as used in \citet{Zahid2014}. We then scale the correction such that the H$\alpha$-weighted correction over the whole galaxy is the same as the integrated value, so that only the radial shape of the correction changes. For this subsample, the measured metallicity gradients are close to flat, with a median of $+0.003$~dex\,kpc$^{-1}$ and values between $-0.07$ and $+0.16$~dex\,kpc$^{-1}$. The radially varying correction therefore steepens the dust attenuation slopes by at most 0.03~mag\,$r_{\mathrm{eff}}^{-1}$ and changes the central attenuation by at most 0.05~mag. We conclude that the radial variations in [NII] correction do not change our results significantly.

Profiles normalized by $r_{\mathrm{eff}}$ (Fig.~\ref{fig:spatially_resolved_profile_re}) show central attenuation similar to that of profiles as a function of physical radius (Fig.~\ref{fig:spatially_resolved_profile}).
We find that the central concentration as function of effective radius, as traced by the slope of the linear fit, is consistent between the low and intermediate mass bins ($-0.51 \pm 0.05$ [$-0.45 \pm 0.32$]~mag\,$r_{\mathrm{eff}}^{-1}$ and $-0.35 \pm 0.11$ [$-0.29 \pm 0.22$]~mag\,$r_{\mathrm{eff}}^{-1}$, respectively), but becomes significantly steeper in the high mass bin ($-0.73 \pm 0.06$ [$-1.01 \pm 0.15$]~mag\,$r_{\mathrm{eff}}^{-1}$). The intercept of the linear fit, i.e., the overall build-up of dust attenuation, also increases with stellar mass, from $0.85 \pm 0.06$ [$0.85 \pm 0.31$]~mag in the low mass bin to $1.76 \pm 0.07$ [$1.62 \pm 0.15$]~mag in the high mass bin, although the difference between the low- and intermediate-mass bins is not significant. This suggests that the more extended, unnormalized radial profiles in units of kpc may directly reflect variations in the effective radius across the sample: around 1–2 kpc, the mean values combine low dust in the outskirts of small galaxies with high central dust in larger galaxies. This result contrasts with \citet{Nelson2015}, who suggested that correcting for size variations of individual galaxies does not significantly affect their results. Given our smaller sample and stricter spatial S/N requirements, selection effects, potentially favoring larger or less attenuated systems, may partially explain this discrepancy. \citet{Ren2026} also fit stacked profiles as a function of effective radius at $1.1<z<1.5$. In their highest mass bin ($9.5<\log M/M_\odot<11.0$), they find a steeper slope ($-1.03\pm0.11$~mag\,$r_{\mathrm{eff}}^{-1}$) that is close to that of our best-resolved high-mass galaxies, as expected since their stacked profiles are corrected for the PSF.

Overall, our results indicate that dust attenuation becomes stronger and more centrally concentrated with increasing stellar mass. By fitting linear profiles to the mean radial attenuation curves as a function of $r/r_{\mathrm{eff}}$, we quantify this trend and find a significant increase in both the central intercept and the profile slope from the low- to high-mass bins.

\subsection{\texorpdfstring{Diversity of Dust Attenuation across Stellar Mass}{Diversity of Dust Attenuation across Stellar Mass}}
\label{sec:analysis2}

Analyzing individual objects rather than stacked profiles allows us to explore the scatter in dust attenuation among galaxies within each mass bin. In Fig.~\ref{fig:scatter_re}, we show the NMAD within each radial bin, color-coded by mass bin. We find the largest scatter in the high-mass bin, while the low- and intermediate-mass bins are comparable for the whole sample (solid lines).
As also seen in the top panels of Fig.~\ref{fig:spatially_resolved_profile}, the distribution of individual attenuation measurements indicates that dust-free galaxies exist across all masses in our sample. At higher mass, however, dust-free systems become less common, while the diversity in attenuation increases. This conclusion is consistent with recent studies, including \citet[][see their Fig.~4]{liu2024} who show that dust attenuation traced by Pa$\alpha$ emission from JWST NIRCam reveals substantial variations between individual massive galaxies at similar redshifts. \citet{matharu2026}, using the JWST NGDEEP+FRESCO Survey, similarly finds heterogeneous spatial dust distributions.

We recover the same overall trend in the high-S/N subset (dashed lines, Fig.~\ref{fig:scatter_re}). In the central region, the scatter in the high-mass bin remains higher than that in the low- and intermediate-mass bins, while at larger radii the three mass bins show comparable scatter. It is worth noting that the central scatter in the high-mass bin is noticeably lower than in the full sample ([1.02]~mag versus 1.28~mag). Even so, it remains higher than the central values in the low- and intermediate-mass bins ([0.42]~mag and [0.65]~mag, respectively). A possible explanation is that the high-S/N selection preferentially removes both the high- and low attenuation outliers, where $\hb$ is detected at a lower significance, thereby reducing the apparent scatter in the high-mass bin while preserving the overall mass dependence.

Selection effects may impact the interpretation of the observed radial scatter of our sample. An annulus enters our analysis only if H$\beta$ is detected, so the largest measurable H$\alpha$/H$\beta$, and hence attenuation, is set by the H$\alpha$ surface brightness relative to the H$\beta$ detection limit. In practice, the dustiest or most heavily obscured galaxies are more likely to be excluded from the sample in the lower-mass bins, which would artificially reduce the observed variance at low masses. However, the fact that the mean dust attenuation in each bin is consistent with stacked measurements from previous studies, as shown in Fig.~\ref{fig:spatially_resolved_profile}, as well as with recent observations at longer rest-frame wavelengths \citep{Fisher2025,markov2024}, suggests that the observed larger scatter in the high-mass bin is largely intrinsic rather than a byproduct of selection bias.

A direct comparison with previous studies of the scatter in Balmer decrements is challenging, as these studies rely on integrated measurements that average over spatial variations within individual galaxies. In the stellar mass and redshift ranges overlapping those of our sample, both \citet{Dominguez2013} and \citet{Pirzkal2024} find an increase in scatter with stellar mass, in qualitative agreement with our results. \citet{Battisti2022} find no mass dependence of the scatter, also consistent with our results given that their sample spans only our low- and intermediate-mass bins ($8\lesssim\log(M_\star/M_\odot)<10.2$). In contrast, studies at higher redshifts report a decrease in scatter with stellar mass (\citealt{Shapley2022}: $2.09\leq z\leq2.61$; \citealt{Karthikeyan2026}: $2.7<z<7$). Future studies of complete galaxy samples spanning a broad redshift and mass ranges with JWST will help establish whether these differences arise from sample selection, measurement methodology, or genuine redshift evolution.

\subsection{Dust-Corrected Star Formation Rate Density Profiles}
\label{sec:analysis3}

We next examine how dust attenuation corrections modify the inferred spatial distribution of star formation (Fig.~\ref{fig:sb_correction}). In all stellar mass bins, the dust-corrected profiles exhibit negative radial gradients, with centrally peaked SFR surface densities. This suggests that the SFR density is not centrally suppressed but instead remains most concentrated towards the inner regions. The normalization of the SFR surface density also increases with stellar mass, an effect that becomes more pronounced after applying the dust correction. These trends are broadly consistent with the results of \citet{Nelson2015} and \citet{Matharu2022}.

We report that the dust-corrected SFR surface density profiles are well described by a single exponential fit (Fig.~\ref{fig:sb_correction}, dashed lines), whose central normalization (intercept of the linear fit in log space) increases with increasing stellar mass from $40.69 \pm 0.03$ in the lowest mass bin, to $40.76 \pm 0.10$ in the intermediate mass bin, and $41.06 \pm 0.03$ in the highest mass bin (in log $H\alpha$ [erg s$^{-1}$ kpc$^{-2}$]). There is no clear systematic correlation between the logarithmic slope of the profiles and stellar mass. These results are consistent with the trends reported by \citet{Nelson2015,Nelson2016}.

We do not detect a statistically significant central excess above the best-fit exponential profile in any of the mass bins; in contrast, \citet{Nelson2015} reported a central enhancement above a single exponential profile in their highest mass bin. They interpreted it as evidence for ongoing bulge growth through in-situ star formation. Such central enhancements are found mainly in massive galaxies more than 0.4~dex above the star-forming main sequence \citep[see][]{Nelson2016}, whereas only 10 galaxies in our high-mass bin meet this criterion. The possible origins of such discrepancies lie in methodological differences and sample selection. We exclude strong X-ray AGNs and manually remove broad-line systems from our sample. \citet{Nelson2015} noted that the inferred central enhancement is sensitive to AGN removal criteria and can disappear under extremely conservative selections. Differences in PSF treatment, signal-to-noise thresholds, and redshift coverage may further contribute to the differing conclusions.

\section{Summary}
\label{sec:summary}

In this paper, we have explored the spatially resolved Balmer Decrement H$\alpha$/H$\beta$ for individual galaxies using line maps from the CLEAR slitless spectroscopy survey \citep{simons2023}. Our sample included 250 star-forming galaxies in the redshift range z $= (0.6, 1.6)$ and a mass range of $\text{logM}/\text{M}_\odot = (8.2,11.4)$. We calculate the spatially resolved attenuation profiles $A_{H\alpha}(r)$ and investigate the statistical trends as well as their scatter. Finally, we compute the dust corrected resolved H$\alpha$ surface brightness profiles and compute the radial star formation rate density. Our results are as follows.

\textbf{Radial dust attenuation increases with stellar mass.}
We find that the radial dust attenuation profiles at H$\alpha$ increase with stellar mass, with the most significant growth occurring in the central kiloparsec, although the difference between the low- and intermediate-mass bins is not significant. %
We report a growth of central attenuation that rises from $0.70 \pm 0.77\ [0.61 \pm 0.39]$~mag in our lowest-mass bin to $1.57 \pm 1.29\ [1.30 \pm 1.01]$~mag in the highest-mass bin. Linear fits to the radius-normalized profiles (see Table~\ref{tab:linear_fits_re}) show increasing intercepts with stellar mass and a significantly steeper slope in the high-mass bin, indicating a more centrally concentrated dust distribution in more massive galaxies.

\textbf{The intrinsic scatter in dust attenuation is largest in the highest-mass galaxies.}
While dust-free systems are present at all stellar masses, the galaxy-to-galaxy dispersion in radial dust attenuation is largest in the high-mass bin, particularly in the inner regions. This enhanced diversity at fixed stellar mass suggests that dust geometry and content become more heterogeneous in massive galaxies.

\textbf{Dust-corrected star formation is centrally peaked, with growing central normalization at higher stellar mass.}
After correcting for dust attenuation, the H$\alpha$-derived SFR surface density profiles are well described by exponential forms, whose central normalization increases with stellar mass, while their logarithmic slopes show no clear systematic mass dependence (see Fig.~\ref{fig:sb_correction} and Table~\ref{tab:ha_exp_fits_re}). The centrally peaked profiles indicate that star formation is not suppressed in galaxy centers over the probed mass and redshift range. %

In summary, this work extends previous studies of the spatially resolved Balmer decrement by measuring $\ha / \hb$ radial profiles in individual galaxies using slitless spectroscopy data. We provide a comprehensive analysis of our selected sample and present the first measurement of radial Balmer decrement profiles normalized by the effective radius for individual galaxies at $0.6<z<1.6$, quantifying the central concentration and buildup of dust as a function of stellar mass, while also putting constraints on the galaxy-to-galaxy scatter in dust attenuation. A larger sample size extending to the most massive galaxies, as well as deeper samples for the least massive galaxies, is required to robustly extend the studies at cosmic noon. Future wide-area surveys with \textit{Roman} grism will substantially improve the census of massive systems, given its wider FOV, while deeper \textit{JWST} observations enable the extension of spatially resolved Balmer decrement measurements to higher redshifts, as well as providing the opportunity to directly analyze the 2D spatial map of Balmer decrement. Expanding beyond H$\alpha$/H$\beta$ to include longer-wavelength hydrogen recombination lines in the Paschen and Brackett series, which are less affected by dust, will provide star formation rates that require smaller dust corrections and more robust constraints on attenuation in heavily obscured regions where H$\beta$ is not detected. Together, these forthcoming datasets will allow a more comprehensive view of the mass dependence, spatial distribution, and cosmic evolution of dust in star-forming galaxies.

\section*{Data availability}

The science-ready data products of the CLEAR survey \citep{simons2023} can be accessed via \citet{CLEAR_HLSP}. The code developed to reproduce the pre-processing, analysis, and figures presented in this work is publicly available on GitHub: \href{https://github.com/2003cy/Balmer-Decrement-CLEAR}{Balmer-Decrement-CLEAR}, \citet{Cheng2026_code}.

\begin{acknowledgements}
We thank the anonymous referee for their constructive report, which improved the manuscript.
 Y.C. acknowledges institutional support from the Max Planck Institute for Astronomy (MPIA), Heidelberg, and Heidelberg University, Department of Physics and Astronomy. Y.C. also thanks Hans-Walter Rix and Henrik Beuther for their supervision and valuable discussions during the early stages of this work. I.G.M. acknowledges Cecilia Molina and the support of the National Astronomy Consortium (NAC) summer program for early exploratory work related to this study. This work is based on data obtained from the Hubble Space Telescope through program number GO-14227. Support for Program number GO-14227 was provided by NASA through a grant from the Space Telescope Science Institute, which is operated by the Association of Universities for Research in Astronomy, Incorporated, under NASA contract NAS5-26555. Portions of this research were performed on the HPC system Raven at the Max Planck Computing and Data Facility (MPCDF). The data presented in this paper were obtained from the Mikulski Archive for Space Telescopes (MAST) at the Space Telescope Science Institute. The specific observations analyzed can be accessed via doi: \href{https://doi.org/10.17909/t9-ctff-wx60}{10.17909/t9-ctff-wx60}.\\

\textbf{Software}: AstroDrizzle \citep{drizzlepac}, Astropy \citep{astropy1,astropy2}, Matplotlib \citep{matplotlib}, NumPy \citep{numpy}, Photutils \citep{photutils}, Pixi \citep{pixi}, Sbcontrast \citep{sbcontrast}, Snakemake \citep{snakemake}\\

\textbf{AI disclosure}: AI tools (\texttt{GPT-5.5}, OpenAI, and \texttt{Opus-4.8}, Anthropic) were used for limited assistance with scripting for batch data retrieval, debugging the pre-processing workflow, and minor grammar corrections. No AI tools were used in the final data analysis scripts. All AI-assisted suggestions were reviewed, tested where applicable, and adapted by the authors, who remain fully responsible for the scientific analysis, results, conclusions, and this manuscript.
\end{acknowledgements}

\bibliographystyle{aa} %
\bibliography{bib} %

\end{document}